\documentclass[num-refs, twocolumn]{wiley-article}

\usepackage{booktabs}
\usepackage{xcolor}
\newcommand{\rev}[1]{#1}

\papertype{Preprint}
\title{\textbf{Quantum Echo State Networks for Multi-Step Forecasting of Chaotic Dynamics}}
\author[1]{Giorgio Panichi}
\author[1]{Francesco Monzani}
\author[1]{Enrico Prati}

\affil[1]{Dipartimento di Fisica "Aldo Pontremoli", Università degli Studi di Milano, Via Celoria 16, 20133, Milan, Italy}

\corraddress{E. Prati, Dipartimento di Fisica "Aldo Pontremoli", Università degli Studi di Milano, Via Celoria 16, 20133, Milan, Italy}
\corremail{enrico.prati@unimi.it}
\fundinginfo{This work was developed in the framework of the ESA project Quantum Readiness for Earth Observation (QR4EO), ESA Contract  No. 4000147474/25/I-DT. }

\begin{document}
\begin{frontmatter}
\maketitle
\begin{abstract}
Predicting chaotic dynamical systems is a central challenge in climate science and Earth observation. We \rev{show} that a quantum echo state network (QESN) implemented on superconducting hardware with fewer than 10 qubits achieves multi-step forecasts of the three-dimensional Lorenz-63 state vector with accuracy comparable to classical echo state networks under a feature-parity benchmarking protocol, as assessed through horizon-resolved NRMSE \rev{on a five-step forecast from one test origin. Direct multi-step forecasting avoids recursively feeding predictions back as inputs, which a measured quantum reservoir cannot support efficiently. A scalability analysis compares larger simulated QESNs and larger classical ESNs on longer time series, achieving median valid prediction times beyond one Lyapunov time. The results assess current device feasibility and scaling opportunities for chaotic time-series forecasting relevant to Earth observation.}
\end{abstract}
\end{frontmatter}
\section{Introduction}
\begin{figure*}
    \centering
    \includegraphics[width=0.9\textwidth]{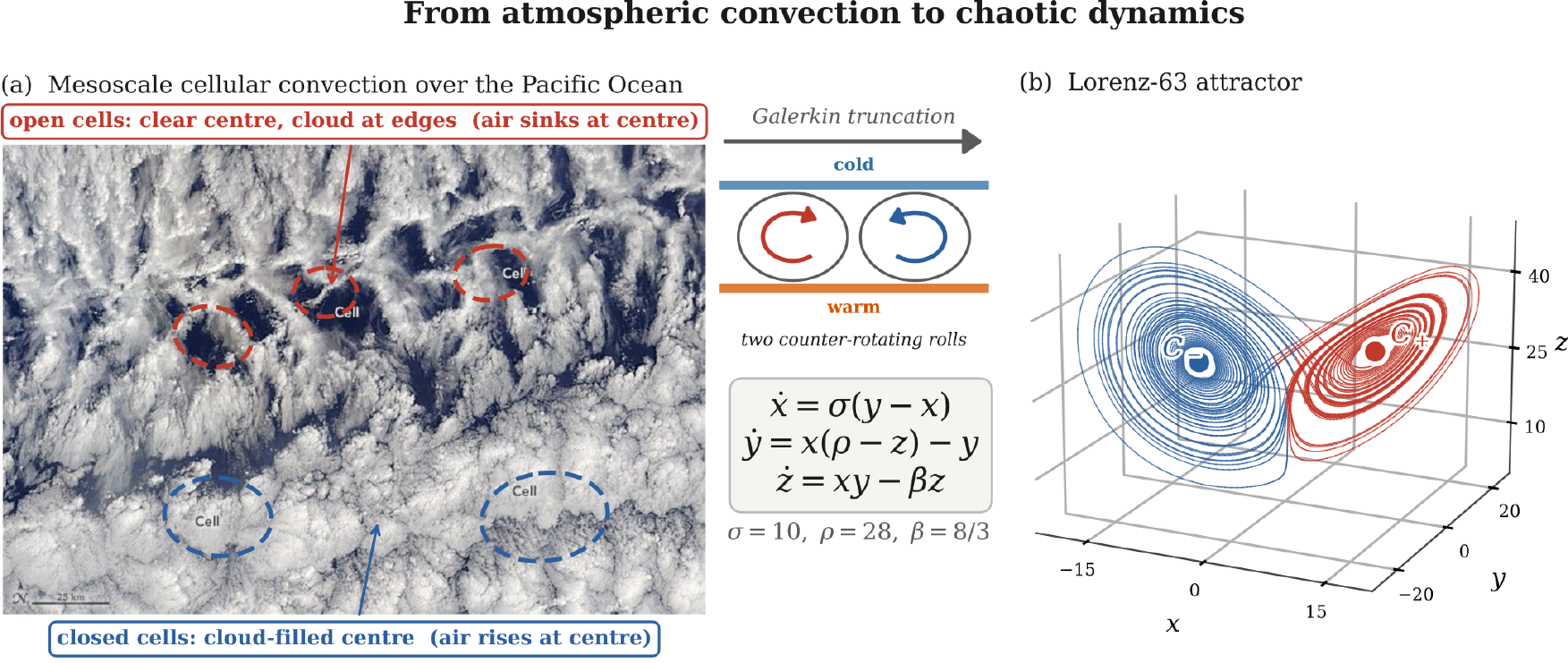}
    \caption{On the left, a mesoscale convective system over the Pacific Ocean, where the interaction between cold and warm air masses gives rise to cellular convective patterns (adapted from \cite{nasa_eo_87456}). Under Galerkin truncation, the dynamics of the system are well captured by a chaotic Lorenz attractor, depicted on the right.}
    \label{fig:convection}
\end{figure*}

Predicting the long-term evolution of chaotic dynamical systems is one of the central open challenges in atmospheric science and Earth Observation (EO) \cite{bauer2015, palmer1993, reichstein2019deep}. Systems such as the Lorenz-63 model \cite{lorenz1963}, originally conceived as a three-dimensional minimal description of atmospheric convection, exhibit extreme sensitivity to initial conditions, \rev{with a characteristic perturbation-growth timescale} known as the Lyapunov time \cite{boffetta2002}, with direct implications for numerical weather prediction, climate modelling, and digital twin of Earth architectures (Fig.~\ref{fig:convection}).

Machine learning approaches to chaotic forecasting have matured considerably in the classical setting \cite{pathak2017using,vlachas2020backprop}, including for Earth observation \cite{reichstein2019deep}. Specifically, reservoir computing (RC) \cite{jaeger2001echo, maass2002real, lukosevicius2009reservoir, monzani2025} has emerged as a particularly attractive paradigm, where a fixed dynamical system projects an input signal into a rich nonlinear feature space, and only a lightweight linear readout is trained, reducing training to a convex ridge-regression problem free of vanishing-gradient pathologies. ESNs can predict chaotic time series with accuracy orders of magnitude beyond prior methods \cite{jaeger2004harnessing}, scale to large spatiotemporally chaotic systems \cite{pathak2018model}, recover Lyapunov exponents from data \cite{pathak2017using}, and match or surpass LSTM and GRU architectures at a fraction of the training cost \cite{vlachas2020backprop, shahi2022prediction}. Subsequent work has extended the approach along multiple directions, including optimised forecast horizons, physics-informed training, next-generation architectures, and systematic hyperparameter studies \cite{ortega2022optimizing, racca2021physicsinformed, gauthier2021nextgen, bollt2021explaining, viehweg2024systematic, kutlu2025input, tanaka2022emerging}.

In recent years, quantum reservoir computing (QRC)  has attracted growing interest as it expands reservoir expressivity while confining all learning to a classical readout \cite{prati2017quantum, qrc_opp, grollier, molteni2023optimization}. Foundational work showed that disordered quantum dynamics can universally emulate nonlinear systems, with as few as 5–7 qubits matching classical networks of hundreds of nodes \cite{fujii2017}. QRC has since emerged as a viable approach for the prediction of nonlinear dynamical systems \cite{fry2023optimizing, chen2020, tran2020, li2024hoqrc, ricci2026quantum}, including chaotic systems where recurrence-free architectures recover Lyapunov spectra directly from data on Lorenz-63 and Lorenz-96 \cite{ahmed2024recurrencefree, ahmed2025robust}. Hardware demonstrations on superconducting processors have further confirmed practical feasibility under realistic noise conditions \cite{connerty2025, ricci2026quantum, hu2024overcoming, kubota2023temporal}.

Beyond QRC, other quantum machine learning approaches, such as variational quantum circuits \cite{mcclean2018} and quantum kernel methods \cite{schuld2019kernel}, have been investigated for predicting chaotic systems. For example, hybrid classical-quantum solvers can directly integrate the Lorenz equations \cite{lorenz_vqls2024}, recursive time-marching algorithms reproduce the chaotic attractor with linear overhead \cite{lorenz_timemarching2025}, and quantum-informed hybrid architectures have reported accuracy gains over purely classical baselines \cite{wang2026qiml}. A systematic assessment concludes that the prospect of a meaningful quantum advantage for operational forecasting remains contingent on substantial hardware advances \cite{tennie2023}, motivating our hardware-aware work.

In this work, we apply a Quantum Echo State Network (QESN) to multi-step forecasting of the Lorenz-63 attractor, validated on IBM Marrakesh superconducting hardware using fewer than 10 qubits. We introduce a multi-horizon direct forecasting protocol in which independent linear readouts produce predictions at multiple future time steps from a single reservoir state, \rev{without recursively feeding predictions back into the reservoir. This is what makes multi-step forecasting practical on hardware: the measured reservoir state cannot be stored and resumed between executions, so a recursive forecast would require a new hardware job, re-running the full input history, for every additional step ahead, whereas the readout bank obtains all forecast leads from a single execution. We use this protocol in two experiments. First, to assess present hardware readiness, we run the QESN on IBM Marrakesh and compare it with classical ESNs under a feature-parity benchmarking protocol, which matches input structure, readout dimension and training procedure, and with persistence and linear-extrapolation forecasts, using fixed, untuned settings for all reservoirs. At eight qubits per branch, the QESN achieves mean forecasting error comparable to this classical baseline on the tested five-step interval, which spans about 0.09 Lyapunov times. Second, to assess scalability, we simulate QESNs with 8-16 qubits per branch, larger than the registers available for the hardware experiment, and compare them with classical ESNs with 108--408 total nodes on forecasts up to two Lyapunov times.}
The work is organized as follows. The Methods Section introduces the QESN architecture, the mid-circuit temporal processing scheme, the quantum feature construction, and the multi-horizon readout. The Experimental Setup Section describes the Lorenz-63 dataset, the feature-parity benchmark, the classical ESN baseline, the quantum backends, and the evaluation metrics. The Results Section presents the forecasting performance on hardware and a scalability analysis \rev{on longer datasets}. Finally, the Discussion and Conclusion Section summarizes the implications, limitations, and future directions of the work.
\section{Methods}
\label{sec:method}
First, the Quantum Echo State Network framework adopted in this work is introduced. The circuit architecture, the temporal processing scheme, the feature construction protocol, and the multi-horizon forecasting strategy are then described in turn.

\subsection{Quantum Echo State Network architecture}
\label{sec:qesn_arch}

\begin{figure*}[t]
\centering
\includegraphics[width=\textwidth]{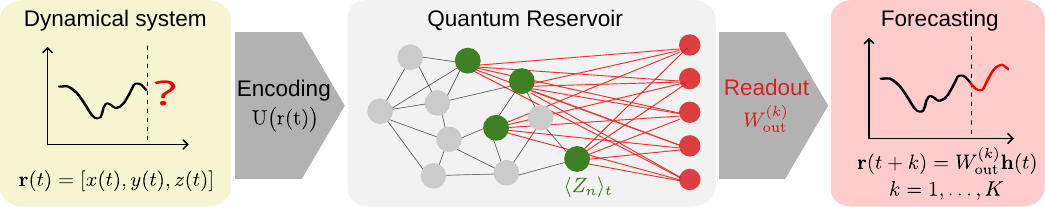}
\caption{Overview of the multi-step Quantum Echo State Network (QESN) workflow for Lorenz-63 forecasting. The multivariate Lorenz time series $\mathbf{r}(t)=[x(t),y(t),z(t)]$ is split into its three scalar components, each driving an independent fixed quantum reservoir. Each reservoir processes the input sequentially through the input-encoding block, the entangling block, mid-circuit measurements, and the controllable damping step described in Sec.~\ref{sec:mid_circuit}. The measured observables are assembled into a feature matrix $H$, whose columns contain the feature vectors $\mathbf{h}(t)$. A collection of independent horizon-specific linear readouts, referred to as the readout bank, produces direct predictions for horizons $k=1,\dots,K$, where $K$ is the maximum forecasting horizon. \rev{The normalized prediction at horizon $k$ is $\widehat{\tilde{\mathbf{r}}}(t+k)=W_{\mathrm{out}}^{(k)}[\mathbf{h}(t);1]$, including an intercept; predictions are transformed back to Lorenz coordinates before evaluation.} The reservoir is fixed, meaning that its quantum operations and circuit parameters are not trained; only the output weights $W_{\mathrm{out}}^{(k)}$ are optimised.}
\label{fig:architecture}
\end{figure*}

The QESN employed in this work follows the reservoir computing paradigm. Namely, a fixed quantum circuit, adapted from Refs.~\cite{monzani2025,ricci2026quantum}, serves as the reservoir, and only a classical linear readout is trained. Figure~\ref{fig:architecture} summarises the full workflow, from the Lorenz input time series to the quantum feature extraction and the multi-horizon linear readout.

The Lorenz state is
\begin{equation}
    \mathbf{r}(t) =
    \begin{bmatrix}
        x(t) \\
        y(t) \\
        z(t)
    \end{bmatrix}.
\end{equation}
Each component is normalised independently using min--max scaling over the retained trajectory,
\begin{equation}
    \tilde{r}_j(t)
    =
    \frac{r_j(t)-r_{j,\min}}{r_{j,\max}-r_{j,\min}},
    \qquad j\in\{x,y,z\},
    \label{eq:normalization}
\end{equation}
where $r_{j,\min}$ and $r_{j,\max}$ are the minimum and maximum values of component $j$ in the retained dataset. \rev{These extrema coincide with those of the first 200 observations, so the reused scaling does not require the five future targets.} To keep the circuit shallow and resource-efficient, three independent quantum reservoirs are used, each driven by one scalar coordinate of the normalised Lorenz trajectory.

Each reservoir consists of a register of $n$ qubits, with Hilbert space
\begin{equation}
    \mathcal{H}_R = (\mathbb{C}^2)^{\otimes n}.
\end{equation}
At each discrete time step~$t$, the scalar input
$u(t)\in\{\tilde{x}(t),\tilde{y}(t),\tilde{z}(t)\}$
driving a given reservoir is injected through a parameterised unitary encoding acting on $\mathcal{H}_R$. The encoding consists of single-qubit rotations about the $X$~axis,
\begin{equation}
    U\bigl(u(t)\bigr)
    =
    \prod_{i=1}^{n}
    R_X^{(i)}\bigl(\kappa\,u(t)\bigr),
    \qquad
    \kappa=\pi,
    \label{eq:encoding}
\end{equation}
where $R_X^{(i)}(\theta)=\exp(-i\theta X_i/2)$ acts on qubit $i$, and $X_i$ is the Pauli-$X$ operator on that qubit. If $\rho_t$ denotes the reservoir density matrix before input encoding at time step $t$, the encoded state is
\begin{equation}
    \rho_t^{\mathrm{enc}}
    =
    U\bigl(u(t)\bigr)\rho_t U^\dagger\bigl(u(t)\bigr).
    \label{eq:encoded_state}
\end{equation}

The encoding rotations are followed by a fixed nearest-neighbour entangling structure implemented through a chain of CNOT gates. Defining
\begin{equation}
    V_{\mathrm{ent}}
    =
    \prod_{i=1}^{n-1}\mathrm{CX}_{i,i+1},
\end{equation}
the state after entanglement is
\begin{equation}
    \rho_t^{-}
    =
    V_{\mathrm{ent}}\rho_t^{\mathrm{enc}}V_{\mathrm{ent}}^\dagger .
    \label{eq:entangling}
\end{equation}
Here, $\mathrm{CX}_{i,i+1}$ denotes a CNOT gate with control qubit $i$ and target qubit $i+1$, $\rho_t^{-}$ is the reservoir state after the entangling operation and before measurement, and $\dagger$ denotes Hermitian conjugation. We refer to Eq.~\eqref{eq:encoding} as the input-encoding block and to Eq.~\eqref{eq:entangling} as the entangling block. Both the rotation scale~$\kappa$ and the entangling pattern are fixed at initialisation and are not trained.

\subsection{Mid-circuit measurements and temporal processing}
\label{sec:mid_circuit}

Temporal processing is implemented by unrolling the reservoir dynamics over the input sequence. For one scalar input branch, one reservoir update consists of the input-encoding block, the entangling block, a mid-circuit measurement, and an ancilla-assisted controllable damping step:
\begin{equation}
    \rho_t
    \xrightarrow{\,U(u(t))\,}
    \rho_t^{\mathrm{enc}}
    \xrightarrow{\,V_{\mathrm{ent}}\,}
    \rho_t^{-}
    \xrightarrow{\,\mathcal{M}\,}
    \rho_t^{\mathrm{meas}}
    \xrightarrow{\,\mathcal{D}_{\theta}\,}
    \rho_{t+1}.
    \label{eq:reservoir_update}
\end{equation}
Here, $U(u(t))$ is the input-encoding unitary defined in Eq.~\eqref{eq:encoding}, $V_{\mathrm{ent}}$ is the nearest-neighbour entangling unitary defined in Eq.~\eqref{eq:entangling}, $\mathcal{M}$ denotes the mid-circuit measurement map, and $\mathcal{D}_{\theta}$ denotes the controllable damping step.

The measurement map $\mathcal{M}$ corresponds to projective measurements of all reservoir qubits in the computational basis. For a bitstring outcome $\mathbf{b}\in\{0,1\}^{n}$, the associated projector is
\begin{equation}
    \Pi_{\mathbf{b}}
    =
    |\mathbf{b}\rangle\langle\mathbf{b}|.
\end{equation}
Conditioned on the outcome $\mathbf{b}$, the post-measurement state is
\begin{equation}
    \rho_{t,\mathbf{b}}^{\mathrm{meas}}
    =
    \frac{
    \Pi_{\mathbf{b}}\rho_t^{-}\Pi_{\mathbf{b}}
    }{
    \mathrm{Tr}\!\left[\Pi_{\mathbf{b}}\rho_t^{-}\right]
    }.
    \label{eq:post_measurement_state}
\end{equation}
The reservoir qubits are not reset after measurement. Instead, the post-measurement state is reused as the input state for the next time step, so that the circuit processes the time series sequentially.

This repeated measurement-and-reuse mechanism provides temporal memory, because the reservoir state at time $t+1$ depends both on the current input and on the post-measurement state generated by previous inputs. In reservoir computing, the relevant stability property is fading memory: recent inputs should influence the current reservoir state more strongly than inputs in the distant past. This property allows the reservoir to retain useful short-term information while progressively suppressing dependence on remote history.

The presence of non-unital noise, such as amplitude damping on real hardware, plays an important role in this setting~\cite{monzani2025}. \rev{The combined encoding, entangling and measurement dynamics can drive the ensemble-averaged state toward the maximally mixed state under suitable mixing conditions, erasing input dependence; measurement alone does not imply this convergence.} Non-unital dynamics can counteract this effect by stabilising the evolution around a nontrivial fixed point, \rev{potentially supporting fading memory and preserving sensitivity to recent inputs, although non-unitality alone does not guarantee fading memory}~\cite{monzani2025}.

To introduce this effect in a controlled and hardware-agnostic manner, we adopt the ancilla-assisted controllable damping surrogate introduced in Ref.~\cite{ricci2026quantum}. After each reservoir measurement, a single reused ancilla qubit is reset before the damping interaction. For each reservoir qubit, the circuit applies a $\mathrm{CX}$ gate from the reservoir qubit to the ancilla, followed by a controlled $R_X$ rotation with angle $\theta=1.5708$. We denote the resulting digital dissipative step by $\mathcal{D}_{\theta}$. This operation biases the reservoir dynamics toward states with enhanced computational-ground-state, \rev{$|0\rangle$}, population and steers the reservoir away from the maximally mixed state without relying solely on uncontrolled physical noise.
\subsection{Feature construction}
\label{sec:features}

The role of the classical feature vector is to convert the measured quantum reservoir state at each time step into a real-valued representation that can be used by the linear readout. In this work, the features are constructed from low-order Pauli-$Z$ observables of the measured reservoir state, adapted from Ref.~\cite{monzani2025}. We denote by $Z_i$ the Pauli-$Z$ operator acting on reservoir qubit $i$. For each time step, the feature vector contains all single-qubit expectations and all distinct pairwise correlations,
\begin{equation}
    \begin{split}
    \mathbf{h}(t) = \bigl(
    &\langle Z_1\rangle_t,\ldots,\langle Z_n\rangle_t,\\
    &\langle Z_1Z_2\rangle_t,\langle Z_1Z_3\rangle_t,\ldots,
    \langle Z_{n-1}Z_n\rangle_t
    \bigr).
    \end{split}
    \label{eq:features}
\end{equation}

The expectation values are estimated from measurement counts. Including two-qubit correlators provides a quadratic lifting of the measured feature space, allowing the classical readout to access multi-qubit correlations without reconstructing the full bitstring distribution. For a reservoir of $n$ qubits, the feature dimension is
\begin{equation}
    D_q = n + \binom{n}{2} = \frac{n(n+1)}{2},
    \label{eq:feature_dim}
\end{equation}
combining $n$ single-qubit observables and $\binom{n}{2}$ pairwise observables. Since the three Lorenz coordinates are processed by independent reservoirs, the concatenated feature vector provided to the multivariate readout has dimension $3D_q$. An initial washout interval of $t_W=40$ steps is discarded \rev{from readout fitting} to suppress dependence on the initial reservoir state.

\subsection{Training of the multi-step forecasting protocol}    
\label{sec:multistep}

\rev{We use} a multi-horizon direct forecasting protocol. \rev{This protocol replaces recursive rollout, in which each prediction is fed back as the next input. Recursive rollout is impractical for a measured quantum reservoir. On hardware, the entire input sequence is encoded in a single circuit, and the reservoir features become available only after all shots have been executed. Because the mid-circuit measurements prevent the reservoir state from being stored and resumed, every additional forecast step would require a new job that re-executes the full input history with the latest prediction appended. The readout bank instead produces all $K$ forecast leads from a single execution.} As illustrated in Fig.~\ref{fig:architecture}, the reservoir features are mapped to a $K$-step forecast through a collection of independent horizon-specific linear readouts, which we refer to as a readout bank. For each horizon $k=1,\ldots,K$, the corresponding readout produces the prediction
\begin{equation}
    \rev{\widehat{\tilde{\mathbf{r}}}(t+k)}
    =
    W_{\mathrm{out}}^{(k)}\,\rev{\boldsymbol\phi(t)},
    \qquad
    k=1,\ldots,K.
    \label{eq:multistep}
\end{equation}
Here, $K=5$ in the main QESN experiments, $\mathbf{h}(t)\in\mathbb{R}^{3D_q}$ is the concatenated feature vector obtained from the three reservoir branches, \rev{$\boldsymbol\phi(t)=[\mathbf h(t);1]$,} and \rev{$W_{\mathrm{out}}^{(k)}\in\mathbb{R}^{3\times(3D_q+1)}$. Targets use the min--max normalization in Eq.~\eqref{eq:normalization}; predictions are transformed back to Lorenz coordinates before scoring.}

Each horizon has its own weight matrix and is trained independently. \rev{All five forecasts use the same feature vector at origin $t=199$ to predict observations 200--204, without averaging across horizons or using future inputs.}

Since the quantum reservoir is fixed, training reduces to solving a convex ridge-regression problem for the readout weights. For each horizon $k$, we solve
\begin{equation}
    \min_{W_{\mathrm{out}}^{(k)}}
    \sum_{t \in \rev{\mathcal{T}_{k}}}
    \left\|
    \rev{\widehat{\tilde{\mathbf{r}}}(t+k) - \tilde{\mathbf{r}}(t+k)}
    \right\|_2^2
    +
    \lambda_k
    \left\|
    W_{\mathrm{out}}^{(k)}
    \right\|_F^2,
    \label{eq:ridge}
\end{equation}
where $\|\cdot\|_2$ denotes the Euclidean norm and $\|\cdot\|_F$ denotes the Frobenius norm. \rev{The fitting origins are $\mathcal T_k=\{t:40\leq t<200-k\}$, giving $160-k$ pairs whose inputs and targets both lie within the observed prefix. Raw reservoir features and the intercept are penalized.} The ridge parameter is fixed horizon by horizon as
\begin{equation}
    \lambda_k = 10^{-3}\,1.4^{k-1}.
    \label{eq:ridge_schedule}
\end{equation}
The same \rev{short-window} training protocol is used for the QESN and for the feature-matched classical ESN baseline\rev{; the larger scalability experiment uses the separately specified standardized readout protocol}. This keeps the optimisation problem classical, convex, and computationally inexpensive, avoiding the optimisation instabilities typical of fully variational quantum models.

\section{Experimental Setup}
\label{sec:setup}
We now turn to the description of the experimental setup employed to achieve the results reported in the next Section. In particular, we present the generation of the synthetic dataset representing the solution of the Lorenz-63 model \cite{lorenz1963}, the feature-parity benchmarking
protocol adopted for a fair comparison between quantum and classical reservoirs,
the quantum hardware and simulation backends, and the evaluation metrics used throughout.
\subsection{Dataset generation}
\label{sec:dataset}
\begin{figure*}[t]
\centering
\includegraphics[width=\textwidth]{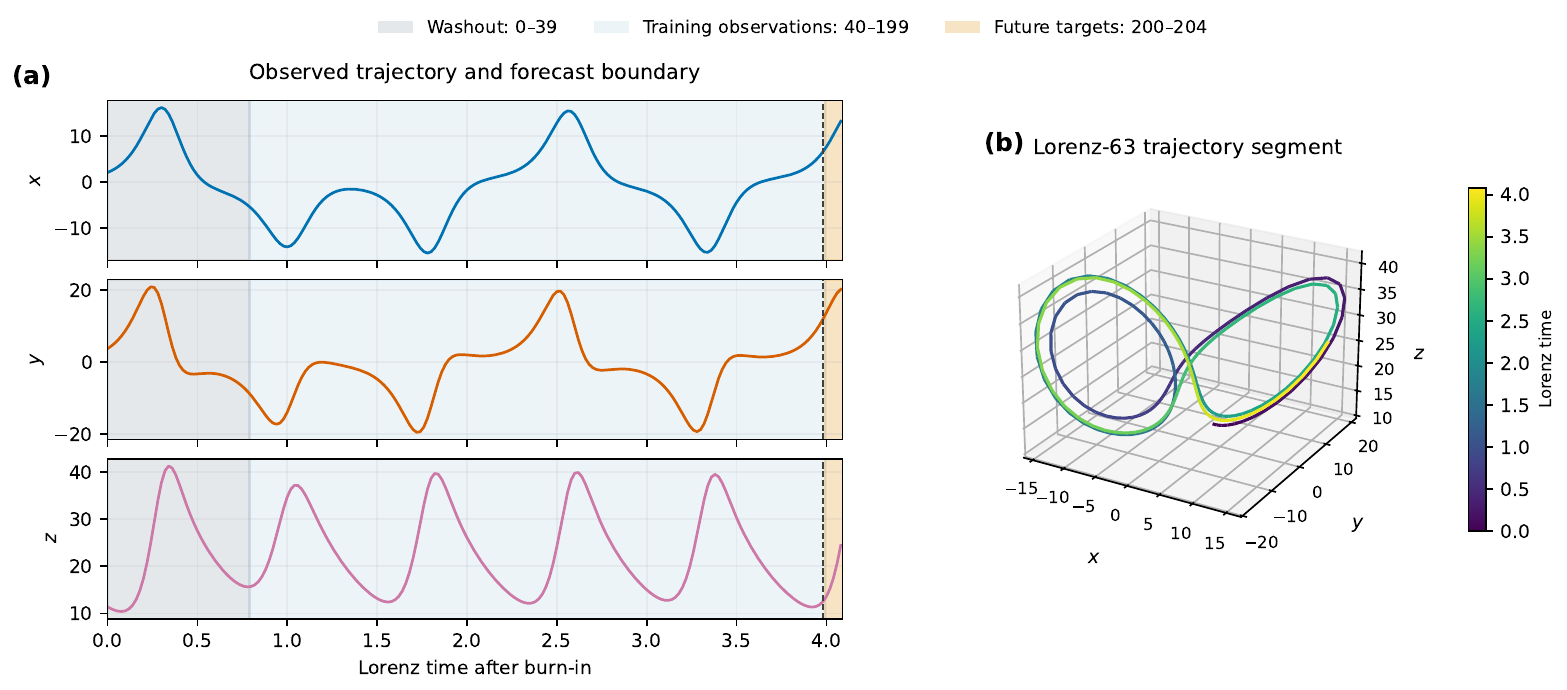}
\caption{\rev{Lorenz-63 data and the window forecast split.
(a) The 205 observations at $\Delta t=0.02$, after the initial integration
burn-in. Observations 0--39 drive the reservoir during washout but are excluded
from readout fitting. Observations 40--199 form the subsequent observed training
interval. The vertical dashed line marks forecast origin 199; observations
200--204 are reserved as future evaluation targets.
(b) The same trajectory segment coloured by Lorenz time after burn-in.
Indices are zero-based; times are
Lorenz time units.}}
\label{fig:dataset}
\end{figure*}

The Lorenz system~\cite{lorenz1963} is a fundamental model for studying chaotic dynamical systems with direct relevance to Earth Observation. Although highly reduced, it reproduces key features of real atmospheric behaviour, including extreme sensitivity to initial conditions. It serves as a controlled and interpretable testbed for validating new forecasting approaches, including quantum methods, before scaling to higher-dimensional geophysical models such as those required for digital twin of Earth applications.
The Lorenz-63 system
\begin{equation}
    \dot{x} = \sigma(y - x),\quad
    \dot{y} = x(\rho - z) - y,\quad
    \dot{z} = xy - \beta z,
    \label{eq:lorenz}
\end{equation}
with standard parameters $\sigma=10$, $\rho=28$, $\beta=8/3$ \cite{lorenz1963}, is integrated using a fourth-order Runge--Kutta solver with timestep $\Delta t = 0.02$. \rev{After a burn-in of 10 Lorenz time units, 205 observations are retained, spanning 0--4.08 time units. The chronological split comprises 40 washout observations, 160 subsequent observed training values, and five future targets,} as shown in Fig.~\ref{fig:dataset}. \rev{The five targets span 0.1 time units, about $0.09\,\tau_L$, where $\tau_L=1.104$ is the Lyapunov time of the Lorenz-63 system for these parameters; the hardware experiment therefore tests short-horizon forecasting, and longer horizons are addressed by the scalability experiment.} The same data split and preprocessing are used for both the quantum model and the classical baseline.

\subsection{Feature-parity benchmarking protocol}
\label{sec:parity}

To \rev{match input structure and readout dimension} between the classical ESN and the quantum ESN, we adopt a feature-parity protocol. The classical ESN reservoir size~$N$ is set equal to the QESN feature dimension $D_q$:
\begin{equation}
    N = D_q = \frac{n_{\mathrm{qub}}(n_{\mathrm{qub}}+1)}{2},
    \label{eq:parity}
\end{equation}
so that both models expose their linear readouts to inputs of identical dimensionality. Since the three Lorenz coordinates are processed by separate reservoirs and concatenated, \rev{both QESN and ESN provide $3D_q$ reservoir features, with an additional intercept in the readout. The sizes in Table~\ref{tab:parity} are per branch.} Benchmarks were carried out for $n_{\mathrm{qub}} \in \{3,4,5,6,7,8\}$. The resulting correspondence between the classical ESN and the quantum ESN is shown in Table~\ref{tab:parity}.

\begin{table}[h]
\centering
\caption{Feature parity between QESN and ESN. For each quantum reservoir size $n_{\mathrm{qub}}$, the ESN reservoir size~$N$ is set equal to the QESN feature dimension~$D_q$.}
\label{tab:parity}
\begin{tabular}{ccc}
\toprule
$n_{\mathrm{qub}}$ & $D_q$ & ESN size $N$ \\
\midrule
3  & 6  & 6  \\
4  & 10 & 10 \\
5  & 15 & 15 \\
6  & 21 & 21 \\
7  & 28 & 28 \\
8  & 36 & 36 \\
\bottomrule
\end{tabular}
\end{table}

\rev{This benchmark matches input separation and readout dimension; differences in feature scales and configuration selection prevent fully isolating reservoir dynamics. Equal ridge penalties need not provide equal effective regularization.}

\subsection{Classical ESN baseline}
\label{sec:esn}

The classical baseline is an echo state network (ESN) with an input layer, a fixed sparse random reservoir, and a trained linear readout. \rev{Three independent branches each receive one scalar input $u_j(t)=2\tilde r_j(t)-1$, with $N=D_q$ nodes per branch. For each branch, $W_{\mathrm{in}}\in\mathbb{R}^{N\times1}$ maps the input into the reservoir, $W\in\mathbb{R}^{N\times N}$ is the recurrent matrix, and the bias $\mathbf b$ and initial state are zero. Omitting the branch index, the reservoir state $\mathbf h(t)\in\mathbb R^N$ after receiving input $u(t)$ is updated as}
\begin{equation}
    \rev{\mathbf{h}(t)}
    =
    (1{-}\alpha)\,\rev{\mathbf{h}(t{-}1)}
    +
    \alpha\,\tanh\!\left(
    \rev{W_{\mathrm{in}}\,u(t)}
    +
    \rev{W\,\mathbf{h}(t{-}1)}
    \right),
    \label{eq:esn_update}
\end{equation}
where $\alpha\in(0,1]$ is the leak rate. The recurrent matrix $W$ is sparse and rescaled so that its spectral radius is equal to $\rho_{\mathrm{ESN}}$, \rev{as a reservoir construction choice, rather than a proof of} the echo-state property. \rev{The three branch states are concatenated, and training} is performed by ridge regression using the same multi-horizon protocol adopted for the QESN.

\rev{All hyperparameters are fixed and listed in Table~\ref{tab:hyperparams}: the ESN settings are the same at every size, with only the number of nodes changing to preserve feature parity; the QESN circuit parameters are the same on hardware and in the noisy simulation; and every method uses the same ridge schedule \cite{monzani2024enforcing, monzani2025, lukosevicius2012practical}.}

\begin{table*}[t] \centering \caption{\rev{Fixed hyperparameters of the hardware experiment. All values are the same for every reservoir size, and the same ridge schedule is used for every method.}} \label{tab:hyperparams} \begin{tabular}{l c p{0.52\textwidth}} \toprule \rev{Parameter} & \rev{Value} & \rev{Rationale} \\ \midrule \rev{ESN spectral radius $\rho_{\mathrm{ESN}}$} & \rev{$0.5$} & \rev{Moderate recurrent strength; below 1, although this alone does not guarantee the echo-state property.} \\ \rev{ESN leak rate $\alpha$} & \rev{$0.3$} & \rev{Each update combines 70\% of the previous state with 30\% of the new response.} \\ \rev{ESN input scale} & \rev{$0.5$} & \rev{With inputs in $[-1,1]$, bounds the direct input contribution to $[-0.5,0.5]$.} \\ \rev{ESN connection probability} & \rev{$0.2$} & \rev{Gives a sparse recurrent network.} \\ \rev{ESN nodes per coordinate} & \rev{$q(q+1)/2$} & \rev{Matches the number of $Z$ and $ZZ$ features of a quantum branch: 36 per branch at $q=8$.} \\ \rev{QESN input rotation scale $\kappa$} & \rev{$\pi$} & \rev{Maps normalized inputs approximately onto rotation angles in $[0,\pi]$.} \\ \rev{QESN damping angle $\theta$} & \rev{$\pi/2$} & \rev{Same value on hardware and in the noisy simulation.} \\ \rev{Shots} & \rev{$1\,000$} & \rev{Hardware sampling budget, also used in the noisy simulation.} \\ \rev{Ridge penalty, all methods} & \rev{$\lambda_k = 10^{-3}\cdot 1.4^{k-1}$} & \rev{Decaying per k increase} \\ \bottomrule \end{tabular} 
\end{table*} 

\subsection{Quantum backends}
\label{sec:backends}

Quantum simulations were performed with Qiskit~\cite{qiskit2019} using a realistic noisy backend model (FakeMarrakesh). Next, the hardware experiments were executed on IBM Marrakesh~\cite{ibmquantum2024}, a superconducting quantum processor. \rev{Each reservoir uses four runs at every reservoir size.}

\subsection{Evaluation metrics}
\label{sec:metrics}

Performance is assessed with horizon-resolved metrics. For each forecast horizon $k$, let
$\mathbf{r}_{i,k}^{\mathrm{true}}\in\mathbb{R}^{3}$ denote the true Lorenz state associated with sample $i$, and let
$\mathbf{r}_{i,k}^{\mathrm{pred}}\in\mathbb{R}^{3}$ denote the corresponding predicted state. The primary accuracy metric is the Normalised Root Mean Square Error (NRMSE). In the reported results, the NRMSE is first computed separately for each Lorenz variable and then averaged over the three components:
\begin{equation}
    \mathrm{NRMSE}_k
    =
    \frac{1}{3}
    \sum_{j\in\{x,y,z\}}
    \frac{
    \sqrt{
    \frac{1}{N_k}
    \sum_{i=1}^{N_k}
    \left(
    r_{i,k,j}^{\mathrm{pred}}
    -
    r_{i,k,j}^{\mathrm{true}}
    \right)^2
    }
    }
    {
    \sigma_j^{\mathrm{true}}
    },
    \label{eq:nrmse}
\end{equation}
where $N_k$ is the number of valid samples at horizon $k$, $r_{i,k,j}^{\mathrm{true}}$ and $r_{i,k,j}^{\mathrm{pred}}$ are the true and predicted values of component $j$, and $\sigma_j^{\mathrm{true}}$ is the standard deviation of component $j$ over the \rev{first 200 observations, including washout, fixed across all horizons and methods. Equation~\eqref{eq:nrmse} is evaluated for each run before averaging over runs. At each forecast horizon $N_k=1$, so the coordinate-wise RMSE reduces to an absolute error; repeated runs do not provide independent test trajectories.}

\rev{Training errors are in-sample reconstructions; forecasting errors use only the five future targets. Per-horizon forecast correlation is not estimated from one target observation. Trajectory curves show mean predictions and their full range across runs, rather than confidence intervals. Persistence predicts $\hat{\mathbf r}(199+k)=\mathbf r(199)$, and two-point linear extrapolation predicts $\hat{\mathbf r}(199+k)=\mathbf r(199)+k[\mathbf r(199)-\mathbf r(198)]$, using the same targets and normalization. The separate error definition used for scalability is specified in Sec.~\ref{sec:scalability}.}

% ════════════════════════════════════════════════════
\section{Results}
\label{sec:results}
We now evaluate the QESN on direct multi-step forecasting of the Lorenz-63 system. We first compare reconstructed trajectories obtained from the classical ESN, the simulated QESN, and the hardware QESN. We then analyse horizon-resolved NRMSE under the feature-parity protocol, and finally investigate how forecasting performance changes with reservoir size.

\subsection{Trajectory reconstruction}

\rev{The hardware QESN, noisy simulated QESN and classical ESN achieve similar forecasting accuracy on the tested Lorenz segment. At $q=8$, their average normalized forecast errors are 0.1471, 0.1576 and 0.1487, respectively. All three outperform persistence (0.5808) and linear extrapolation (0.1933) on average over the five forecast leads. Figure~\ref{fig:benchmark_main} shows the training reconstructions in panel~a, the direct forecasts in panel~c, and the corresponding errors in panels~d and~f.}

\subsection{Performance scaling with reservoir size}

As the number of qubits increases from 3 to~8, the QESN exposes a larger feature space through single-qubit and pairwise observables. \rev{The horizon-resolved heatmaps in Fig.~\ref{fig:benchmark_main}b show how training and forecasting errors vary with size and lead time; improvement is not uniformly monotonic. Longer-horizon forecasting and larger configurations are assessed separately in Sec.~\ref{sec:scalability}.}

\subsection{Comparison with classical ESN baseline}

\begin{figure*}[p]
\centering
\includegraphics[width=\textwidth,height=0.68\textheight,keepaspectratio]{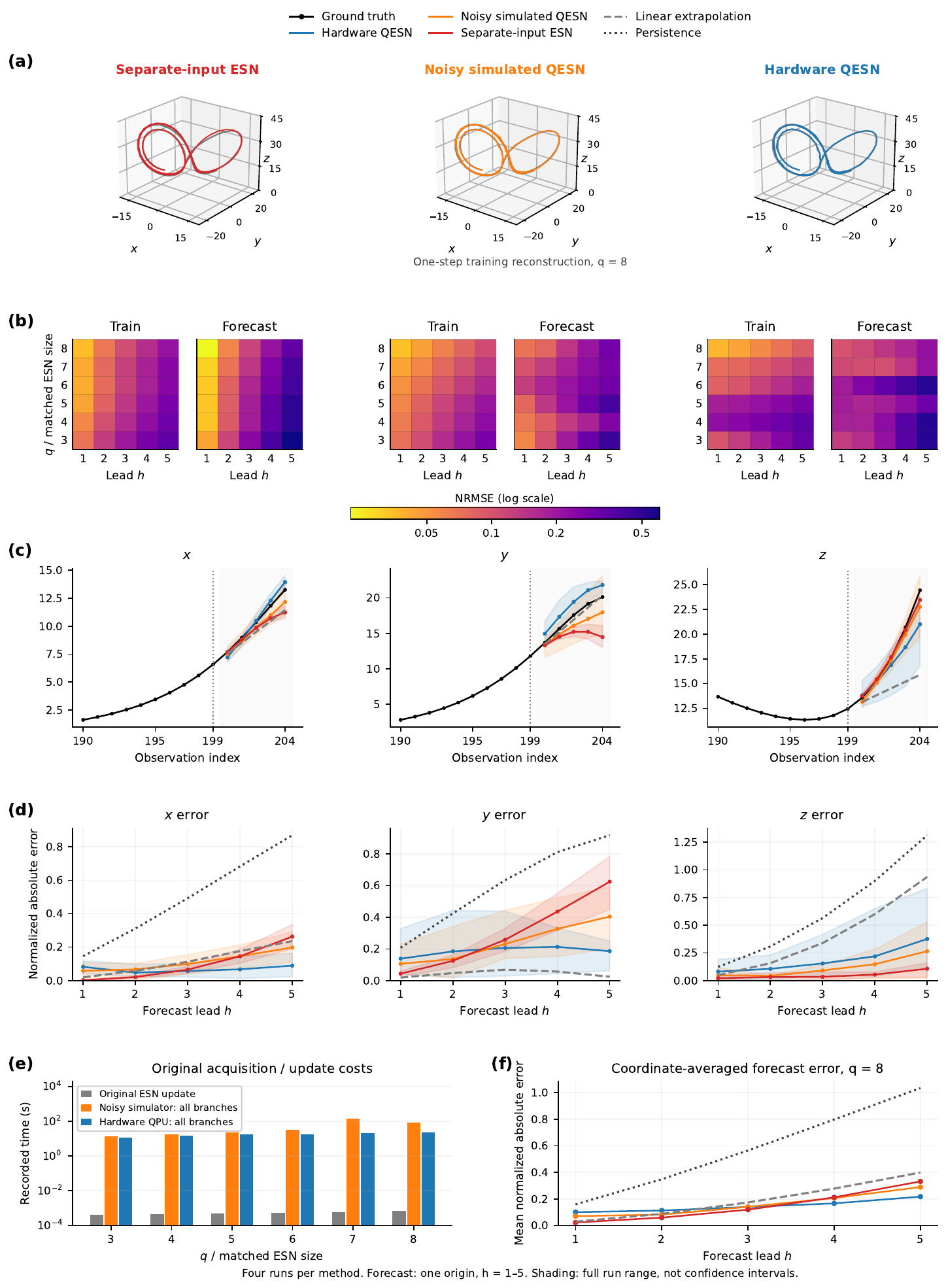}
\caption{\rev{Lorenz-63 benchmark with the fixed settings of Table~\ref{tab:hyperparams}.
(a) One-step in-sample training reconstructions at $q=8$, averaged across runs.
(b) Training and forecasting NRMSE versus reservoir size and forecast lead,
using each coordinate's standard deviation over the first 200 observations.
All six heatmaps share a logarithmic color scale spanning their full pooled
range, with yellow indicating lower error and dark purple higher error.
The separate-input ESN has $3q(q+1)/2$ total nodes, partitioned into three
equal branches. Its spectral radius, leak rate, input scale and connectivity
are fixed at 0.5, 0.3, 0.5 and 0.2, respectively, for all sizes.
(c) Direct forecasts issued at observation 199 for observations 200--204,
with $\Delta t=0.02$, compared with ground truth and linear extrapolation.
The separate-input ESN has three 36-node branches at $q=8$.
(d) Coordinate-wise normalized absolute forecast errors; (f) their average
over coordinates. Errors are computed for each run before averaging.
Curves average four hardware runs, four noisy-simulation runs, and four runs
of the separate-input ESN. Shading in (c,d) denotes the full run range,
not confidence intervals. Persistence and two-point linear extrapolation
provide reference forecasts.
(e) Recorded execution costs: local simulator wall time for all three
branches including feature decoding, QPU time summed over the three
coordinate jobs, and the state-update time of an ESN of the same size.
These have different timing scopes and do not support a speed comparison.
All readouts use the ridge schedule of Table~\ref{tab:hyperparams} and a
40-observation washout.}}
\label{fig:benchmark_main}
\end{figure*}

\rev{Under the feature-parity protocol, the eight-qubit hardware QESN and separate-input classical ESN have comparable mean NRMSE for this case study. Matching the three-branch structure and readout dimension controls these aspects of the comparison. Figure~\ref{fig:benchmark_main}e reports the recorded execution costs: simulator wall time for the three branches including feature decoding, QPU time summed over the three coordinate jobs, and the state-update time of an ESN of the same size. These quantities have different scopes and do not support a speed comparison.}

\subsection{Scalability analysis}
\label{sec:scalability}

\rev{To assess longer-horizon forecasting, we compare simulated QESNs with $q\in\{8,12,16\}$ qubits per coordinate branch against joint-input and separate-input classical ESNs. The QESNs provide $D=3q(q+1)/2\in\{108,234,408\}$ observable features; classical reservoirs contain $D$ total nodes per member. This study complements the hardware demonstration by assessing scaling opportunities.}

\rev{Training uses 40\,000 observations after a 2\,000-step washout,
with $\Delta t=0.006$ and $\tau_L=1.104$. For each lead
$h=1,\ldots,368$, a ridge readout predicts
$\widehat{\mathbf x}_{t+h\mid t}
=W_{\mathrm{out}}^{(h)}\boldsymbol\phi_t+\mathbf b^{(h)}$,
covering up to $2\tau_L$.}

\rev{Let $\mathbf h_t$ denote the current reservoir features and $\mathbf x_t=\mathbf r(t)$ the Lorenz state.
We compare three readout feature vectors:
\begin{align}
\boldsymbol\phi_t^{\mathrm{current}}
&=\mathbf h_t,\\
\boldsymbol\phi_t^{\mathrm{linear}}
&=[\mathbf h_t;\mathbf h_{t-10};
   \mathbf h_{t-20};\mathbf h_{t-30}],\\
\boldsymbol\phi_t^{\mathrm{quadratic}}
&=[\mathbf h_t;\mathbf d_t;
   (z_{t,i}z_{t,j})_{1\leq i\leq j\leq44}],
\end{align}
where semicolons denote concatenation,
$\mathbf d_t=[\widetilde{\mathbf x}_t;
\widetilde{\mathbf x}_{t-20};
\widetilde{\mathbf x}_{t-40};
\widetilde{\mathbf x}_{t-60}]$ contains standardized observations $\widetilde x_{t,j}=(x_{t,j}-\mu_j)/\sigma_j$ using fixed calibration means and standard deviations (distinct from the min--max encoding inputs),
and $\mathbf z_t=[\mathbf p_t;\mathbf d_t]$.
Here, $\mathbf p_t$ contains the first 32 principal-component
scores of the standardized reservoir features. The quadratic
readout adds all squares and distinct pairwise products,
following the polynomial-delay approach of
Gauthier et al.~\cite{gauthier2021nextgen}, adapted here to include
reservoir features. These additions are computed classically
from stored data and require no further reservoir runs satisfying operational requirements analogous to the main hardware experiments.}

\rev{All readouts use the same 39\,572 training pairs. Feature
standardization and principal components are fitted only on
training data, and each forecast uses information available
at its origin. Ridge penalties maximize median forecast reach
on eight validation trajectories, with ties resolved by mean
squared error. Readout weights remain fixed during testing.}

\rev{Each evaluation set contains 20 Lorenz trajectories generated
from different initial conditions. Along each trajectory,
we issue forecasts from 25 positions spaced 20 observation
steps apart. At each position, the model uses the available
history to predict the next 368 steps, giving 500 forecasts
per evaluation set.}

\rev{At each forecast lead, we measure the Euclidean distance
between the predicted and true states, normalized by the
root-mean-square magnitude of the Lorenz state:
\begin{equation}
E_t(h)=
\frac{\|\widehat{\mathbf{x}}_{t+h\mid t}
-\mathbf{x}_{t+h}\|_2}
{\sqrt{\langle x^2+y^2+z^2\rangle_{\mathrm{cal}}}}.
\end{equation}
The average in the denominator is calculated once over a
pretraining calibration segment and kept fixed for all
models and horizons. The valid prediction time (VPT) is
the first lead at which $E_t(h)$ reaches or exceeds 0.4,
meaning that the prediction error reaches 40\% of this
reference state magnitude.}

\rev{We report the median VPT across forecasts and interquartile ranges (IQR).}

\begin{figure*}[p]
\centering
\includegraphics[width=\textwidth,height=0.78\textheight,keepaspectratio]{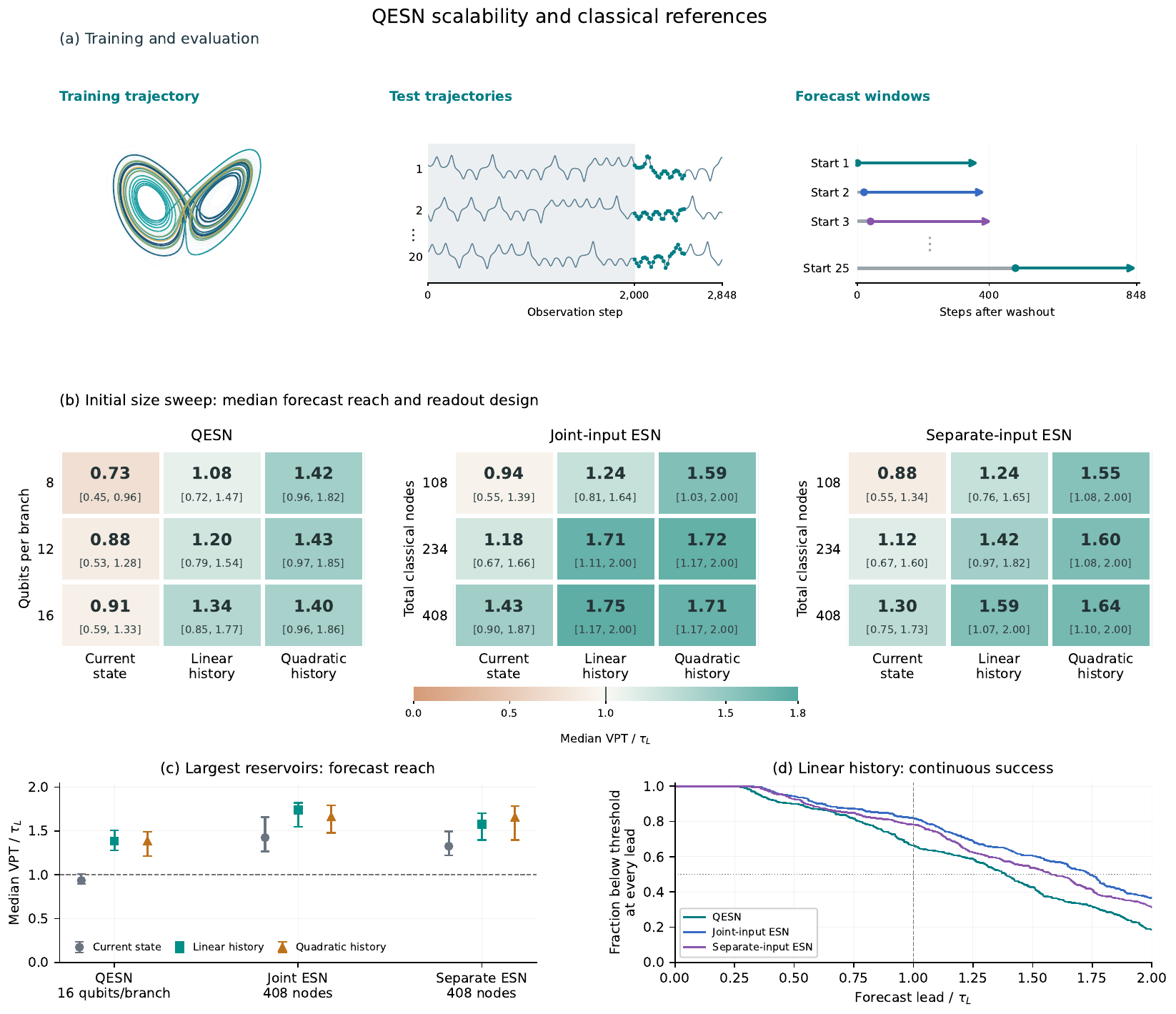}
\caption{\rev{QESN scalability and classical references. (a) Training and evaluation protocol. (b) Median valid prediction
time (VPT) versus reservoir size and readout, with IQR. (c) Largest-reservoir comparisons on a separate shared
evaluation set. (d) Continuous success for linear-history readouts on the
same set: the fraction of origins below threshold at every preceding lead.
Each set comprises 20 trajectories with 25 origins each; VPT uses the
0.4 normalized-error threshold and forecasts extend to $2\tau_L$.}}
\label{fig:scaling}
\end{figure*}

\rev{The size sweep (Fig.~\ref{fig:scaling}b) shows that both reservoir
size and readout choice affect QESN forecast reach. Current-state
readouts remain below one Lyapunov time, whereas linear-history
readouts exceed it at all tested sizes and improve with increasing
size. Quadratic-history readouts reach approximately $1.4\tau_L$
across all three sizes, with no consistent improvement from adding
qubits. The history-only cubic reference remains below one Lyapunov
time without using a reservoir.}

\rev{On a separate evaluation set of 500 forecasts from 20 trajectories
(Fig.~\ref{fig:scaling}c), the 16-qubit QESN with linear history
achieves a median VPT of $1.39\tau_L$. The same frozen readout
reaches $1.32\tau_L$ on a second evaluation set, supporting median
forecast reach beyond one Lyapunov time under the tested simulation
conditions. Classical ESNs achieve similar median VPTs:
$1.74\tau_L$ for joint inputs and $1.58\tau_L$ for separate inputs.
Panel~d shows the fraction of forecasts that remain below the error
threshold throughout each forecast horizon.}

\section{Discussion and Conclusion}
\label{sec:discussion}

We have presented a Quantum Echo State Network for multi-step forecasting of
chaotic dynamics, executed on IBM Marrakesh superconducting hardware. Such quantum artificial intelligence algorithm operates with \rev{a number of qubits ranging from 3 to 8}, fixed entangling layers, and mid-circuit measurements, confirming that quantum reservoir computing is compatible with current NISQ devices. \rev {Despite the impossibility of re-injecting the output   in the quantum reservoir, the multi-horizon direct forecasting protocol introduced here enables the forecast of multiple timesteps with a NRMSE below 0.2}. \rev{Under the feature-parity benchmarking framework, the eight-qubit hardware QESN achieves mean forecasting NRMSE comparable to the separate-input classical ESN of 36 nodes on the tested five-step interval, which spans about $0.09\tau_L$.}
The limited circuit depth and shot budget (${\sim}1000$) \rev{used demonstrate execution} on presently available hardware.

Execution on IBM Marrakesh \rev{demonstrates feasibility for the tested hardware conditions}. Indeed, non-unital noise, and in particular amplitude damping, can \rev{support fading memory and prevent convergence to the maximally mixed state under suitable dynamical conditions} \cite{kubota2023temporal, borondo2023, monzani2025, chen2020}.
Moreover, the architecture appears compatible with NISQ devices, since training reduces to a classical ridge regression on fixed reservoir features, requiring no variational optimisation, and \rev{uses} only modest circuit depth and shot budget (${\sim}1000$).
\rev{Together, these properties support the present hardware readiness of the approach. In the scalability experiment, which simulates larger registers exactly, the 16-qubit QESN with linear history reaches median valid prediction times over the Lyapunov time. 
These results indicate longer-horizon potential paving the way towards operational use cases. Alternative readouts can reuse stored observables and input history without rerunning hardware, whereas larger registers or changed circuits require new acquisition.}

The results \rev{assess quantum reservoir computing} for
chaotic time-series forecasting relevant to Earth Observation, with the
Lorenz-63 system serving as a controlled and interpretable proof of concept
for the nonlinear dynamics underlying atmospheric and geophysical processes.
Extension to higher-dimensional systems, observational noise, and larger qubit
counts \rev{is needed to assess} the pathway toward quantum reservoir computing as a
viable component of digital twin of Earth architectures.

% ════════════════════════════════════════════════════
\section*{Acknowledgements}
This work was developed in the framework of the ESA project Quantum Readiness for Earth Observation (QR4EO), ESA Contract  No. 4000147474/25/I-DT. 
\section*{Conflict of Interest}
The Authors declare no conflict of interest.
\section*{Author Contributions}
G.P. developed the simulation and implemented the algorithms, G.P, F.M and E.P. conceived, and E.P. coordinated this research. All the Authors contributed to discuss the results and to the writing of the manuscript.
\section*{Data Availability Statement}
The data that support the findings of this study are available from the corresponding author upon reasonable request.
\bibliography{bibliography}
\end{document}